\documentclass[journal, hidelinks]{IEEEtran}
\usepackage{amsmath,amsfonts}
\newcommand{\Cramer}[0]{Cr\'{a}mer}
\usepackage{amssymb}
\usepackage{array}
\usepackage[caption=false,font=normalsize,labelfont=sf,textfont=sf]{subfig}
\usepackage{textcomp}
\usepackage{stfloats}
\usepackage{graphicx}
\usepackage{cite}
\usepackage{orcidlink}
\usepackage{xcolor}
\definecolor{revgrslcolor}{RGB}{0,90,160}

\begin{document}

\title{Bias-Aware Uncertainty for Doppler Weather Radar:\\ Biased \Cramer{} Rao Lower Bounds for the Statistical Moments of a Gaussian Random Process}

\author{Tworit Dash\, \orcidlink{0000-0003-3127-8841}, \IEEEmembership{Student Member, IEEE}, and Alexander Yarovoy, \IEEEmembership{Fellow, IEEE}
        % <-this % stops a space
\thanks{Manuscript received Feb. 13, 2024.}
\thanks{The authors are with the Microwave Sensing, Signals and Systems (MS3), Delft University of Technology, Delft 2628, the Netherlands (e-mail: T.K.Dash@tudelft.nl; A.Yarovoy@tudelft.nl).}
}% <-this % stops a space

% \markboth{Journal of \LaTeX\ Class Files,~Vol.~13, No.~9, September~2014}%
% {Shell \MakeLowercase{\textit{et al.}}: Bare Demo of IEEEtran.cls for Journals}

\maketitle
\begin{abstract}
 The problem of finite-sample performance assessment for weather-radar Doppler moment estimation is addressed. Moment estimators are commonly used with short coherent dwells, finite signal-to-noise ratio (SNR), bounded Doppler search intervals, and positivity constraints on power and spectral width. Under these practical conditions, the estimator can become biased, so the locally unbiased \Cramer{}-Rao bound (CRB) may no longer be the relevant variance reference. This letter develops an estimator-specific biased CRB for the parametric spectrum estimator (PSE) applied to a one-component Gaussian Doppler spectrum. The required bias-gradient matrix is computed from a score identity and deterministic Sobol low-discrepancy quadrature over the full complex Gaussian covariance model. The quadrature nodes are fixed integration points, not Monte Carlo noise realizations used to estimate numerical variance. Numerical comparisons show that the biased CRB explains regimes where the PSE standard deviation falls below that of the unbiased CRB, especially for short records, broad spectra, and low SNR. The resulting bound provides a practical uncertainty model for calibration, dwell-time selection, and adaptive radar processing when estimator bias cannot be neglected.

\end{abstract}


\IEEEpeerreviewmaketitle

\section{Introduction}

 A Doppler weather radar does not only report that precipitation is present; it also reports how strongly it scatters, how fast the scatterers move on average, and how broad the velocity distribution is. These three Doppler moments are then used for precipitation estimation, velocity retrieval, turbulence interpretation, data quality control, and radar-mode design. In each of these uses, the number attached to the moment is only half of the information. The processor also needs to know how uncertain that number is. With the advent of modern fast-scanning phased-array radars (PARs), optimal resource allocation for adaptive radar operation (e.g., optimal beamforming and dwell time allocation) often requires an estimate of uncertainty \cite{Pappas2026AdaptiveRadar}. 

 This uncertainty is easiest to understand through a short-dwell example. Suppose a fast-scanning radar collects only a small number of pulses from a resolution cell containing a broad Doppler spectrum. The fitted mean velocity and spectral width may still look physically reasonable because the estimator enforces nonnegative power, positive width, and a bounded Doppler interval. However, these same constraints can shift the average estimator output away from the true moment. The estimate then has both variance and bias. In that regime, comparing the estimator variance with a locally unbiased \Cramer{}-Rao bound (CRB) can be misleading: a biased estimator may have a variance below the unbiased CRB without contradicting estimation theory. Here `local' refers to conditions that make the estimator biased with incomplete information content about the parameters; e.g., limited dwell time and constraints on the parameters for the optimization. And `locally unbiased' does not mean that the estimators are unbiased in these local regimes, but rather that the typical CRB computation does not take bias into account, by default assuming the estimators are unbiased. The unbiased-CRB computed with those local conditions is often called the inverse sensitivity \cite[Eq.~(4)]{Levin1965PowerEstimation}, or the theoretical variance \cite[Appendix.~B]{Dash2024}.

 The locally unbiased CRB appears often in the literature. Classical weather-radar literature often uses pulse-pair and periodogram estimators, and unbiased CRBs for Gaussian random processes. The purpose of those analyses is to observe how the estimator's numerical variance compares with the locally unbiased CRBs, not for any operational use case such as uncertainty-aware adaptive resource allocation. Furthermore, Levin's likelihood \cite{Levin1965PowerEstimation}, Frehlich's approximate Gaussian-process CRBs \cite{Frehlich1993} based on Whittle likelihood, and Zrnic's moment-estimation results \cite{Zrnic1977,Zrnic1979EstimationEchoes,Doviak1993} connect Doppler-spectrum shape, SNR, and dwell time to accuracy, but their bounds describe locally unbiased estimation. In our previous work on parametric spectral estimator (PSE) \cite{Dash2024, Dash2024IncoherentPrecipitation}, we have generalized the likelihood and locally unbiased CRB formulations to include a system parameter $L$ that quantifies the number of incoherent echo records with similar statistical properties. These formulations, however, did not describe the estimator-specific uncertainty of the constrained PSE by considering the bias.

 The consequences can affect operations. If a calibration routine, quality-control filter, or phased-array radar (PAR) scheduler uses an uncertainty value that assumes local unbiasedness, it may assign the wrong confidence to a retrieved moment exactly when the dwell is short, the SNR is low, or the weather spectrum is broad. For example, a scan controller deciding whether to spend more pulses on a cell should not use a covariance model for an ideal unbiased estimator if the implemented processor is a constrained finite-sample PSE. It should use a covariance reference that follows the mean response of that processor. The errors affect not only the moments but also all parameters directly or indirectly related to the signal correlation. For example, for a dual-polarized radar, the typical short-dwell-time-integrated retrieved parameters, such as correlation coefficient, differential reflectivity, and so on, can also be assigned incorrect uncertainty estimates, which can have greater ramifications for detecting/tracking severe storms.

 Therefore, this letter develops an estimator-specific biased CRB for the full complex Gaussian covariance model of the PSE, retaining finite-record slow-time covariance and $L$ independent realizations. Although mathematically the independent incoherent realizations are retained in the formulation to make the analysis more general and to support spectral averaging of random processes, in practice, they can also be interpreted as independent realizations from nearby range cells or as fast electronic scans of the same volume. Its central quantity is the sensitivity of the estimator mean with respect to the true Doppler moments. A score identity converts this bias-gradient calculation into a Gaussian expectation, evaluated with deterministic Sobol low-discrepancy quadrature \cite{Sobol1967,Niederreiter1992}. The validation is performed by comparing the biased CRBs with the numerical variance of the estimator, using extensive Monte Carlo simulations.

% {\color{revgrslcolor} The resulting bound is useful beyond the specific numerical examples. It provides an uncertainty reference for calibration, dwell-time selection, incoherent averaging, PAR resource allocation, and adaptive processing \cite{Pappas2026AdaptiveRadar} whenever Doppler moments are produced by a biased finite-sample estimator. 
 In addition to radar applications that constitute random processes, the proposed logic can be transferred to other radar covariance models, including broad frequency estimation and extended-target angle estimation, because the construction only requires a likelihood, an estimator, and the score identity for the estimator mean.

The main body of the paper is organized as follows. Section \ref{sec:methodology} presents the biased CRB formulation for PSE. Section \ref{sec:results} compares the biased CRB, unbiased CRB, and Monte Carlo PSE variance. Section \ref{sec:Con} concludes the paper. 
\section{Biased CRB for PSE}\label{sec:methodology}

\subsection{Finite-sample covariance model}

 For a given set of Doppler moments, the covariance model assigns a probability to every finite echo record that the radar could observe. Processing these possible records with the PSE produces a corresponding distribution of estimated moments. This output distribution is defined implicitly by the data model and the estimator; its probability density need not be derived explicitly. The biased bound requires only its mean and how that mean changes with the true moments.

Let $\mathbf{y}_{\ell}\in\mathbb{C}^{N}$ denote the $\ell$th coherent baseband record, where $N$ is the number of correlated slow-time samples and $L$ records share the same moments but are statistically independent. For a single Gaussian Doppler component,
\begin{equation}
    \mathbf{y}_{\ell}\sim \mathcal{CN}\!\left(\mathbf{0},\mathbf{C}(\boldsymbol{\theta})\right),
    \quad
    \boldsymbol{\theta}=
    \begin{bmatrix}\mu_{fn}&\sigma_{fn}&P\end{bmatrix}^{T},
    \label{eq:pse_data_model}
\end{equation}
 where $\mu_{fn}$, $\sigma_{fn}$, and $P$ are the normalized mean Doppler frequency, normalized spectral width, and signal power. The covariance between samples $m$ and $n$ is
\begin{equation}
    \begin{aligned}
    [\mathbf{C}(\boldsymbol{\theta})]_{mn}
    &=P\exp\!\left(j2\pi\mu_{fn}(m-n)
    -2\pi^{2}\sigma_{fn}^{2}(m-n)^{2}\right)\\
    &\quad+\sigma_{n}^{2}\delta_{mn},
    \end{aligned}
    \label{eq:pse_covariance}
\end{equation}
for $m,n=0,\ldots,N-1$, with receiver-noise power $\sigma_n^2$ \cite{Nguyen2008}, \cite{DashPrecipitationPrior}. This covariance preserves the finite-record correlation and Doppler-resolution effects.

For $\mathbf{Y}=\{\mathbf{y}_{\ell}\}_{\ell=1}^{L}$, the covariance-form log-likelihood is the logarithm of the joint data density. The log-likelihood and PSE are
\begin{align}
    \mathcal{L}(\boldsymbol{\theta};\mathbf{Y})
    &\equiv\log p(\mathbf{Y};\boldsymbol{\theta}) \nonumber\\
    &=-LN\log\pi-L\log\det\mathbf{C}
    -\sum_{\ell=1}^{L}\mathbf{y}_{\ell}^{H}\mathbf{C}^{-1}\mathbf{y}_{\ell},
    \label{eq:pse_log_likelihood}\\
    \widehat{\boldsymbol{\theta}}=T(\mathbf{Y})
    &=\arg\max_{\boldsymbol{\alpha}\in\Theta}
    \mathcal{L}(\boldsymbol{\alpha};\mathbf{Y}),
    \label{eq:pse_estimator}
\end{align}
 where $\Theta$ is the physically admissible parameter set. The constant $-LN\log\pi$ does not affect the maximizer, but it is retained so that $\mathcal{L}$ and $\log p$ denote exactly the same quantity. The positivity of $P$ and $\sigma_{fn}$ is imposed via their logarithms, yielding a smooth mapping from unconstrained optimization variables to physical moments. 
The Whittle-likelihood-based PSE instead approximates the Fourier-domain ordinates as independent \cite{Whittle1953EstimationSeries}, as in the periodogram likelihood of \cite[eq. (14)]{Dash2024}. We do not consider the Whittle-likelihood-based PSE here in order to retain the finite-sample dependence between Fourier-domain ordinates and the associated covariance information, including effects due to spectral leakage.

\subsection{From estimator distribution to a biased bound}

 Repeated records generated at the same $\boldsymbol{\theta}$ generally produce different PSE outputs. Their average, bias, and local mean response are
\begin{equation}
    \boldsymbol{\eta}=\mathbb{E}_{\boldsymbol{\theta}}[T(\mathbf{Y})],\quad
    \mathbf{b}=\boldsymbol{\eta}-\boldsymbol{\theta},\quad
    \mathbf{G}=\frac{\partial\boldsymbol{\eta}}
    {\partial\boldsymbol{\theta}^{T}}
    =\mathbf{J}_{3}+\frac{\partial\mathbf{b}}
    {\partial\boldsymbol{\theta}^{T}},
    \label{eq:G_definition}
\end{equation}
 where $G_{ij}$ states how the average $i$th estimated moment changes for a small change in the true $j$th moment, and $\mathbf{J}_3$ is the identity matrix. Thus $\mathbf{G}=\mathbf{J}_3$ for a locally unbiased estimator, whereas, coupling, or constraint-induced changes in the mean appear directly in $\mathbf{G}$.

The Fisher information describes how strongly nearby values of the moments change the distribution of the measured records. For the proper complex Gaussian model,
\begin{equation}
    [\mathbf{I}(\boldsymbol{\theta})]_{ij}
    =L\,\mathrm{Re}\!\left\{
    \mathrm{tr}\!\left(\mathbf{C}^{-1}\mathbf{C}_{i}
    \mathbf{C}^{-1}\mathbf{C}_{j}\right)\right\},
    \quad \mathbf{C}_{i}=\frac{\partial\mathbf{C}}{\partial\theta_i}.
    \label{eq:fim_complex_gaussian}
\end{equation}
 Let $\boldsymbol{\Sigma}_{\widehat{\boldsymbol{\theta}}}$ denote the covariance matrix of the PSE output. The locally unbiased and estimator-specific biased lower-bound matrices are denoted by $\boldsymbol{\Sigma}^{\mathrm{uCRB}}$ and $\boldsymbol{\Sigma}^{\mathrm{bCRB}}$, respectively:
\begin{align}
    \boldsymbol{\Sigma}_{\widehat{\boldsymbol{\theta}}}
    &\succeq \boldsymbol{\Sigma}^{\mathrm{uCRB}}(\boldsymbol{\theta})
    \triangleq \mathbf{I}^{-1}(\boldsymbol{\theta}),
    \label{eq:unbiased_crb}\\
    \boldsymbol{\Sigma}_{\widehat{\boldsymbol{\theta}}}
    &\succeq \boldsymbol{\Sigma}^{\mathrm{bCRB}}(\boldsymbol{\theta})
    \triangleq \mathbf{G}(\boldsymbol{\theta})
    \mathbf{I}^{-1}(\boldsymbol{\theta})
    \mathbf{G}^{T}(\boldsymbol{\theta}).
    \label{eq:biased_crb}
\end{align}
 The estimator covariance on the left is the same in both inequalities; the superscripts distinguish the two lower-bound matrices. The biased form in \eqref{eq:biased_crb} follows \cite{Fessler1993Cramer-RaoReconstruction} and reduces to \eqref{eq:unbiased_crb} when $\mathbf{G}=\mathbf{J}_3$. Its diagonal entries bound the variances of the three PSE estimates. Compared with the locally unbiased analyses of Levin, Frehlich, and Zrnic \cite{Levin1965PowerEstimation,Frehlich1993,Zrnic1977,Zrnic1979EstimationEchoes}, it retains both the finite-record covariance and the estimator's own mean response, with $L$ explicit in the likelihood and information.

\subsection{Deterministic evaluation of the mean response}

 A direct calculation would perturb each true moment, recompute the PSE average, and numerically differentiate it. Instead, the score identity finds the same local response at one value of $\boldsymbol{\theta}$. It weights each PSE output by how strongly the probability of its input record changes when a true moment is varied. This probability-change weight is the score,
\begin{align}
    s_j(\mathbf{Y};\boldsymbol{\theta})
    &=\frac{\partial\mathcal{L}(\boldsymbol{\theta};\mathbf{Y})}
    {\partial\theta_j}
    =\frac{\partial\log p(\mathbf{Y};\boldsymbol{\theta})}
    {\partial\theta_j},\nonumber\\
    \mathbf{G}
    &=\mathbb{E}_{\boldsymbol{\theta}}
    \!\left[(T(\mathbf{Y})-\boldsymbol{\eta})\mathbf{s}^{T}\right].
    \label{eq:G_score_identity}
\end{align}
 The centering is valid because $\mathbb{E}_{\boldsymbol{\theta}}[\mathbf{s}]=\mathbf{0}$: the probabilities of all possible records always sum to one, so their total derivative is zero. For the covariance model,
\begin{align}
    s_j
    &=-L\,\mathrm{Re}\!\left\{\mathrm{tr}(\mathbf{C}^{-1}\mathbf{C}_j)\right\}
    +\sum_{\ell=1}^{L}\mathrm{Re}\!\left\{
    \mathbf{y}_{\ell}^{H}\mathbf{C}^{-1}\mathbf{C}_j
    \mathbf{C}^{-1}\mathbf{y}_{\ell}\right\}.
    \label{eq:complex_score}
\end{align}

 The expectation in \eqref{eq:G_score_identity} is an average over all possible finite measurement vectors. To show the complex integration explicitly, stack the real and imaginary parts of the $L$ records as $\mathbf{Y}_{R},\mathbf{Y}_{I}\in\mathbb{R}^{NL}$. Then
\begin{align}
    \boldsymbol{\eta}
    &=\int_{\mathbb{R}^{NL}}\!\int_{\mathbb{R}^{NL}}
    T(\mathbf{Y}_{R}+j\mathbf{Y}_{I})
    p(\mathbf{Y}_{R}+j\mathbf{Y}_{I};\boldsymbol{\theta})
    \,\mathrm{d}\mathbf{Y}_{I}\,\mathrm{d}\mathbf{Y}_{R},
    \label{eq:eta_integral}\\
    \mathbf{G}
    &=\int_{\mathbb{R}^{NL}}\!\int_{\mathbb{R}^{NL}}
    \left[T(\mathbf{Y}_{R}+j\mathbf{Y}_{I})-\boldsymbol{\eta}\right]
    \mathbf{s}^{T}(\mathbf{Y}_{R}+j\mathbf{Y}_{I};\boldsymbol{\theta})
    \nonumber\\[-1mm]
    &\hspace{9mm}\times
    p(\mathbf{Y}_{R}+j\mathbf{Y}_{I};\boldsymbol{\theta})
    \,\mathrm{d}\mathbf{Y}_{I}\,\mathrm{d}\mathbf{Y}_{R}.
    \label{eq:G_integral}
\end{align}
 Equations \eqref{eq:eta_integral} and \eqref{eq:G_integral} integrate the correlated physical echo coordinates under the parameter-dependent density $p$. The Cholesky factorization $\mathbf{C}=\mathbf{A}\mathbf{A}^{H}$ changes these coordinates to independent standard-normal variables without reducing the dimension. Let $\mathbf{a}_{\ell},\mathbf{b}_{\ell}\sim\mathcal{N}(\mathbf{0},\mathbf{J}_{N})$ be independent, where $\mathbf{J}_{N}$ is the $N\times N$ identity matrix, and define
\begin{equation}
    \mathbf{Y}(\mathbf{a},\mathbf{b})
    =\left\{
    \mathbf{A}\frac{\mathbf{a}_{\ell}+j\mathbf{b}_{\ell}}{\sqrt{2}}
    \right\}_{\ell=1}^{L},
    \label{eq:cholesky_mapping}
\end{equation}
 where $\mathbf{a}=[\mathbf{a}_{1}^{T},\ldots,\mathbf{a}_{L}^{T}]^{T}$ and $\mathbf{b}=[\mathbf{b}_{1}^{T},\ldots,\mathbf{b}_{L}^{T}]^{T}$ belong to $\mathbb{R}^{NL}$. The same expectations now have a separable standard-normal density:
\begin{align}
    \boldsymbol{\eta}
    &=\int_{\mathbb{R}^{NL}}\!\int_{\mathbb{R}^{NL}}
    T(\mathbf{Y}(\mathbf{a},\mathbf{b}))
    \phi_{NL}(\mathbf{a})\phi_{NL}(\mathbf{b})
    \,\mathrm{d}\mathbf{b}\,\mathrm{d}\mathbf{a},
    \label{eq:eta_real_integral}\\
    \mathbf{G}
    &=\int_{\mathbb{R}^{NL}}\!\int_{\mathbb{R}^{NL}}
    \left[T(\mathbf{Y}(\mathbf{a},\mathbf{b}))-\boldsymbol{\eta}\right]
    \mathbf{s}^{T}(\mathbf{Y}(\mathbf{a},\mathbf{b});\boldsymbol{\theta})
    \nonumber\\[-1mm]
    &\hspace{9mm}\times
    \phi_{NL}(\mathbf{a})\phi_{NL}(\mathbf{b})
    \,\mathrm{d}\mathbf{b}\,\mathrm{d}\mathbf{a},
    \label{eq:G_real_integral}
\end{align}
 Here $\phi_{NL}(\mathbf{v})=(2\pi)^{-NL/2}\exp(-\mathbf{v}^{T}\mathbf{v}/2)$. Thus, the first pair of integrals uses correlated real and imaginary echo samples and the density $p$, whereas the second pair uses independent standardized real coordinates $\mathbf{a}$ and imaginary coordinates $\mathbf{b}$. The parameter dependence is transferred from the integration density into the Cholesky map $\mathbf{A}(\boldsymbol{\theta})$.

For numerical integration, concatenate the two real vectors as $\mathbf{x}=[\mathbf{a}^{T},\mathbf{b}^{T}]^{T}\in\mathbb{R}^{d}$, where $d=2NL$. The $K$ fixed points $\mathbf{u}_q\in(0,1)^d$ are taken from the Sobol low-discrepancy sequence introduced in \cite{Sobol1967}; its discrepancy and convergence properties for quasi-Monte Carlo quadrature are detailed in \cite{Niederreiter1992}. Unlike independent random draws, these points are constructed to cover the $d$-dimensional unit hypercube uniformly. Each coordinate $u_{q,r}$ is mapped to a standard-normal coordinate by

\begin{align}
    \zeta_{q,r}
    &=\Phi^{-1}(u_{q,r}),
    \quad q=1,\ldots,K,\quad r=1,\ldots,d,
    \nonumber\\
    \Phi(x)
    &=\int_{-\infty}^{x}\frac{e^{-t^{2}/2}}{\sqrt{2\pi}}\,\mathrm{d}t,
    \nonumber\\
    \mathbf{a}_{q}
    &=[\zeta_{q,1},\ldots,\zeta_{q,NL}]^{T},
    \quad
    \mathbf{b}_{q}
    =[\zeta_{q,NL+1},\ldots,\zeta_{q,2NL}]^{T},
    \nonumber\\
    \mathbf{Y}_{q}
    &=\mathbf{Y}(\mathbf{a}_{q},\mathbf{b}_{q}).
    \label{eq:sobol_normal_nodes}
\end{align}
 The index $q$ identifies one of the $K$ deterministic quadrature nodes, while $r$ identifies one real coordinate within that node. Equation~\eqref{eq:sobol_normal_nodes} shows where every $\zeta_{q,r}$ is used: the first $NL$ coordinates form $\mathbf{a}_{q}$ and the remaining $NL$ form $\mathbf{b}_{q}$. Each vector is reshaped into $L$ length-$N$ vectors for \eqref{eq:cholesky_mapping}, producing one complete measurement-space node $\mathbf{Y}_{q}$ containing $NL$ complex echo samples. The PSE and score are evaluated at these nodes, yielding
\begin{align}
    \widehat{\boldsymbol{\eta}}
    &=\frac{1}{K}\sum_{q=1}^{K}T(\mathbf{Y}_q),
   \quad
    \widehat{\mathbf{s}}
    =\frac{1}{K}\sum_{q=1}^{K}\mathbf{s}(\mathbf{Y}_q;\boldsymbol{\theta}),
    \label{eq:eta_quadrature}\\
    \widehat{\mathbf{G}}
    &=\frac{1}{K}\sum_{q=1}^{K}
    (T(\mathbf{Y}_q)-\widehat{\boldsymbol{\eta}})
    (\mathbf{s}(\mathbf{Y}_q;\boldsymbol{\theta})-
    \widehat{\mathbf{s}})^{T}.
    \label{eq:G_quadrature}
\end{align}
 For each $q$, both terms in \eqref{eq:G_quadrature} have already used the complete $N\times L$ measurement node. The function $T(\mathbf{Y}_{q})$ fits the three PSE parameters using all $NL$ complex samples. Each score component uses the sum over the $L$ records in \eqref{eq:complex_score}; within every record, its $N$ sample coordinates are contracted through the matrix quadratic form. Thus, the only remaining sum in \eqref{eq:G_quadrature} is the average over the $K$ deterministic integration nodes. The value of $K$ controls numerical integration accuracy and does not increase the physical number of records, which remains $L$. Centering the score removes a finite-quadrature residual that is zero in the exact expectation. Sobol discrepancy tends to zero as $K$ increases for regular integrands, while the numerical optimizer prevents a universal convergence rate from being claimed; convergence is therefore checked by increasing $K$. The evaluated biased bound is
\begin{equation}
    \widehat{\boldsymbol{\Sigma}}^{\mathrm{bCRB}}
    =\widehat{\mathbf{G}}\mathbf{I}^{-1}(\boldsymbol{\theta})
    \widehat{\mathbf{G}}^{T}.
    \label{eq:numerical_bcrb}
\end{equation}

\section{Numerical Results}\label{sec:results}

 The bound was evaluated for a one-component Gaussian spectrum. The unbiased CRB used \eqref{eq:fim_complex_gaussian}, while the biased CRB used \eqref{eq:numerical_bcrb} with deterministic Gaussian nodes. Monte Carlo PSE standard deviations are shown only to validate the biased CRBs. For reproducibility, the spectral-width, incoherent-record, and SNR sweeps use $K=512$, $K=128$, and $K=64$ deterministic Sobol nodes per operating point, respectively. The corresponding Monte Carlo references use 100, 500, and 100 realizations, respectively. Power standard deviations are plotted in dB using the local transformation $10\log_{10}P$. The results are interpreted as a radar-design question: for a chosen dwell length, incoherent averaging level, and SNR, which covariance should be assigned to the moment estimate delivered by the PSE processor?

\begin{figure}[!t]
    \centering
    \includegraphics[width=.88\columnwidth]{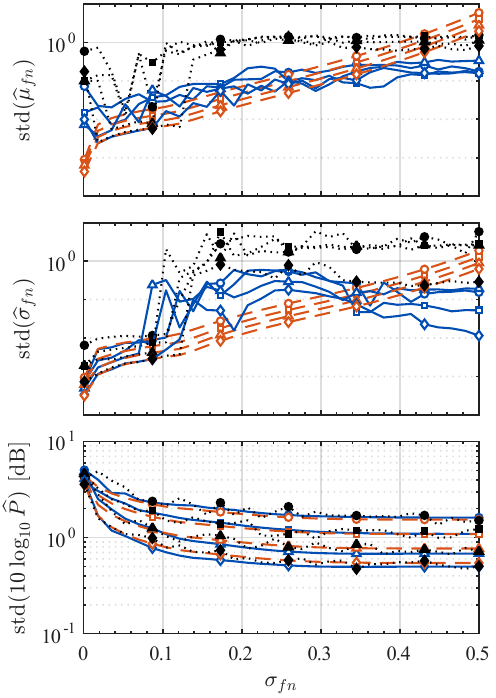}\\[0mm]
    \includegraphics[width=.78\columnwidth]{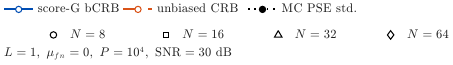}
    \caption{Standard-deviation bounds and numerical PSE standard deviations versus normalized spectral width, with true $\mu_{fn}=0$, $P=10^{4}$, and $\mathrm{SNR}=30$ dB. The power panel is shown as $\mathrm{std}(10\log_{10}\widehat{P})$ in dB. Blue solid, orange dashed, and black dotted curves denote the score-identity biased CRB, locally unbiased CRB, and Monte Carlo PSE standard deviation; marker shape encodes $N$.}
    \label{fig:bcrb_std}
\end{figure}

 Fig.~\ref{fig:bcrb_std} shows the bounds in standard-deviation form. For narrow spectra and longer records, the estimator is close to locally unbiased and the usual CRB remains useful. As the spectrum broadens, the finite record contains less Doppler-shape information, and the PSE can become biased because noisy data are mapped to an admissible Gaussian spectrum. The Monte Carlo PSE standard deviation may then fall below the locally unbiased CRB. This is not a contradiction; the comparison must include estimator bias. Operationally, the plot identifies when an adaptive radar should stop using the unbiased CRB as its measurement-covariance.

 To isolate incoherent averaging, a second experiment fixes $\sigma_{fn}=0.5$ and varies $L=1,\ldots,16$. This represents repeated PAR looks or neighboring cells with locally constant moments. The full PSE likelihood contains an explicit product over $L$ independent covariance observations, so the Fisher information scales with $L$ through \eqref{eq:fim_complex_gaussian}, while the biased bound also captures the changing PSE mean.

\begin{figure}[!t]
    \centering
    \includegraphics[width=.88\columnwidth]{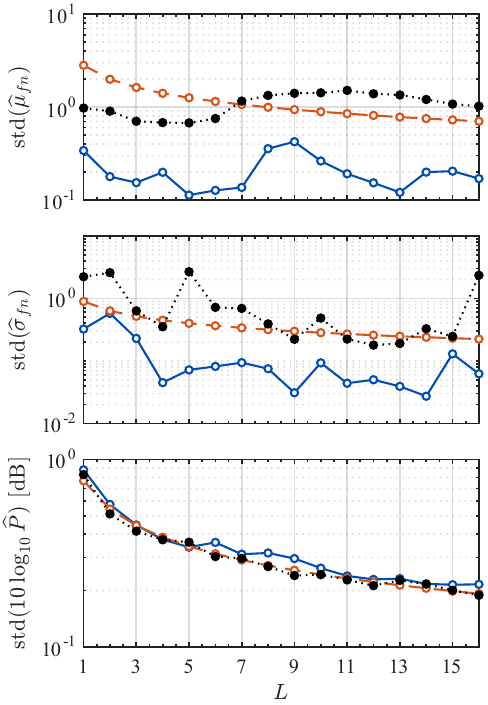}\\[0mm]
    \includegraphics[width=.78\columnwidth]{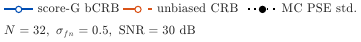}
    \caption{Standard-deviation bounds and numerical PSE standard deviations versus independent incoherent records, with true $N=32$, $\mu_{fn}=0$, $\sigma_{fn}=0.5$, $P=10^{4}$, and $\mathrm{SNR}=30$ dB. The power panel is in dB. Curve styles are as in Fig.~\ref{fig:bcrb_std}.}
    \label{fig:bcrb_L_snr}
\end{figure}

 Fig.~\ref{fig:bcrb_L_snr} shows that, for the mean estimate at small-to-moderate $L$, the PSE standard deviation can fall below the locally unbiased CRB while remaining above the biased CRB. This apparent violation is explained by estimator bias, not by a failure of the Fisher information. Increasing $L$ reduces random fluctuation, but it does not improve Doppler resolution inside each length-$N$ record as increasing $N$ would. The power estimate improves with $L$, whereas the width estimate remains less regular because estimator sensitivity also limits performance.

\begin{figure}[!t]
    \centering
    \includegraphics[width=.88\columnwidth]{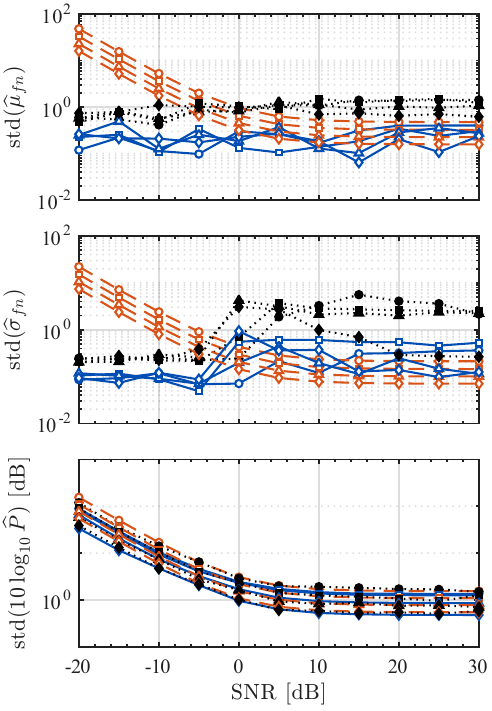}\\[0mm]
    \includegraphics[width=.78\columnwidth]{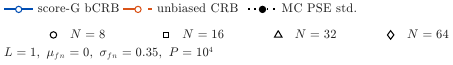}
    \caption{Standard-deviation bounds and numerical PSE standard deviations versus SNR, with true $L=1$, $\mu_{fn}=0$, $\sigma_{fn}=0.35$, and $P=10^{4}$. The power panel is in dB. Curve styles are as in Fig.~\ref{fig:bcrb_std}.}
    \label{fig:bcrb_snr}
\end{figure}

 Finally, Fig.~\ref{fig:bcrb_snr} fixes $L=1$, $\mu_{fn}=0$, $\sigma_{fn}=0.35$, and $P=10^{4}$, and sweeps SNR from $-20$ to $30$ dB for several $N$. At low SNR, the covariance is weakly sensitive to the Doppler parameters, so the locally unbiased CRB can be very large. The biased CRB follows the effective sensitivity of the implemented PSE and gives a practical benchmark across the transition from noise-limited to estimator-limited behavior. For tracking, scheduling, or parameter selection, the assigned covariance should describe uncertainty after the estimator has transformed the data.

\section{Conclusions}\label{sec:Con}
 This letter formulates a finite-sample biased CRB for the PSE estimates of signal power, mean Doppler, and spectral width. The locally unbiased and biased CRBs describe lower bounds for the same estimator covariance, but they treat estimator bias differently. The locally unbiased CRB applies when the estimator bias and its local gradient are zero at the parameter value of interest. The biased CRB includes the local gradient of the PSE mean, or equivalently the gradient of its bias. Therefore, when the finite record length or the parameter constraints bias the PSE, a numerical variance below the locally unbiased CRB does not violate the CRB inequality; the biased CRB gives the relevant lower bound.

The finite-sample Gaussian covariance model assigns a probability to each possible echo record, and the PSE maps each record into three moment estimates. Together, they define the distribution of the estimated moments. The score identity uses this distribution to calculate how the mean PSE estimate changes locally with the true moments. The required expectations are evaluated with deterministic Sobol quadrature over the finite-sample model. Monte Carlo simulations are used only to compare the biased CRBs with the numerical PSE variance.

The numerical results show where the distinction between the two bounds becomes important. For longer records and favorable SNR, the PSE approaches the locally unbiased regime and the two bounds become similar. For short coherent dwells, broad spectra, low SNR, or active parameter constraints, the PSE can be biased and its numerical variance can fall below the locally unbiased CRB while remaining consistent with the biased CRB. This behavior is important when an uncertainty value is assigned to a retrieved Doppler moment. In calibration, quality control, selection of coherent dwell or incoherent averaging, and adaptive PAR scheduling, using only the locally unbiased CRB can give an inconsistent uncertainty reference for the estimator used by the radar processor.

The formulation is not restricted to precipitation Doppler returns. By replacing the covariance model and the estimator, the same procedure can be applied to broad-frequency estimation, extended-target angle estimation, and other finite-sample radar problems in which limited resolution or parameter constraints introduce bias.

\appendices

\section*{Acknowledgment}

{\setlength{\emergencystretch}{1em}
This work is supported by the \textit{Phased Array Radar for Atmospheric Research} (PHARA) project from the Dutch Research Council (NWO) (Research Infrastructure (RI): national consortia; file number 175.2021.038).\par}

\ifCLASSOPTIONcaptionsoff
  \newpage
\fi

\bibliographystyle{IEEEtran}

\bibliography{references} 

\end{document}